\documentclass[conference]{IEEEtran}
\usepackage{tikz}
\usetikzlibrary{arrows.meta,decorations.pathreplacing}
\usepackage[T1]{fontenc}
\usepackage{amsmath,amssymb,amsthm}
\usepackage{graphicx}
\usepackage{cite}
\usepackage{braket}
\usepackage{xcolor}
\usepackage[hidelinks]{hyperref}

\newtheorem{theorem}{Theorem}
\newtheorem{lemma}[theorem]{Lemma}
\newtheorem{proposition}[theorem]{Proposition}

\theoremstyle{definition}

\theoremstyle{remark}

\title{Variable-Length Stop-Feedback Coding over Pure-State Binary
Classical--Quantum Channels}
\author{
    \IEEEauthorblockN{Matteo Zecchin}
    \IEEEauthorblockA{
        Communication Systems Department, EURECOM\\
        06410 Sophia Antipolis, France\\
        zecchin@eurecom.fr
    }
    \and
    \IEEEauthorblockN{Osvaldo Simeone}
    \IEEEauthorblockA{
        Institute for Intelligent Networked Systems (INSI)\\
        Northeastern University London\\
        E1W 1LP London, UK\\
        o.simeone@nulondon.ac.uk
    }
}

\begin{document}
\maketitle

\begin{abstract}
    Stop feedback and variable-length coding are known to substantially improve finite-length achievable rates over classical memoryless channels compared with fixed-blocklength coding.
    In this work, we show that analogous gains hold for binary pure-state classical--quantum channels.
    Specifically, for a fixed average error probability and an average transmission-length constraint, we construct quantum variable-length stop-feedback (VLSF) codes that attain a higher asymptotic rate than fixed-blocklength coding.
    Their achievable rates approach this limit without the square-root rate penalty generally associated with fixed-blocklength codes, establishing zero dispersion.
\end{abstract}

\begin{IEEEkeywords}
    Classical--quantum channels, variable-length coding, stop-feedback, quantum information theory.
\end{IEEEkeywords}

\section{Introduction}

Stop feedback allows a receiver to halt transmission by sending a noiseless STOP signal once enough evidence for reliable decoding has been collected.
This enables variable-length coding strategies in which the transmission length is random.
Although noiseless feedback does not increase the Shannon capacity of a memoryless channel \cite{shannon1956zero}, variable-length coding can substantially improve finite-length performance.
In particular, under an expected-length constraint $\ell$ and a fixed average error probability $\varepsilon$, variable-length stop-feedback (VLSF) coding approaches the classical first-order rate limit $C_{\mathrm{Sh}}/(1-\varepsilon)$, where $C_{\mathrm{Sh}}$ is the Shannon capacity, with a rate penalty of order $\log\ell/\ell$ \cite{polyanskiy2011feedback}.
In contrast, fixed-blocklength coding with blocklength $\ell$ generally incurs an inverse-square-root penalty $1/\sqrt{\ell}$, which can be substantial at short blocklengths and practical error probabilities \cite{polyanskiy2010finite}.
The absence of this square-root penalty in VLSF coding is known as zero dispersion \cite{polyanskiy2010finite}.

\begin{figure}[t]
    \centering
    \includegraphics[width=\linewidth]{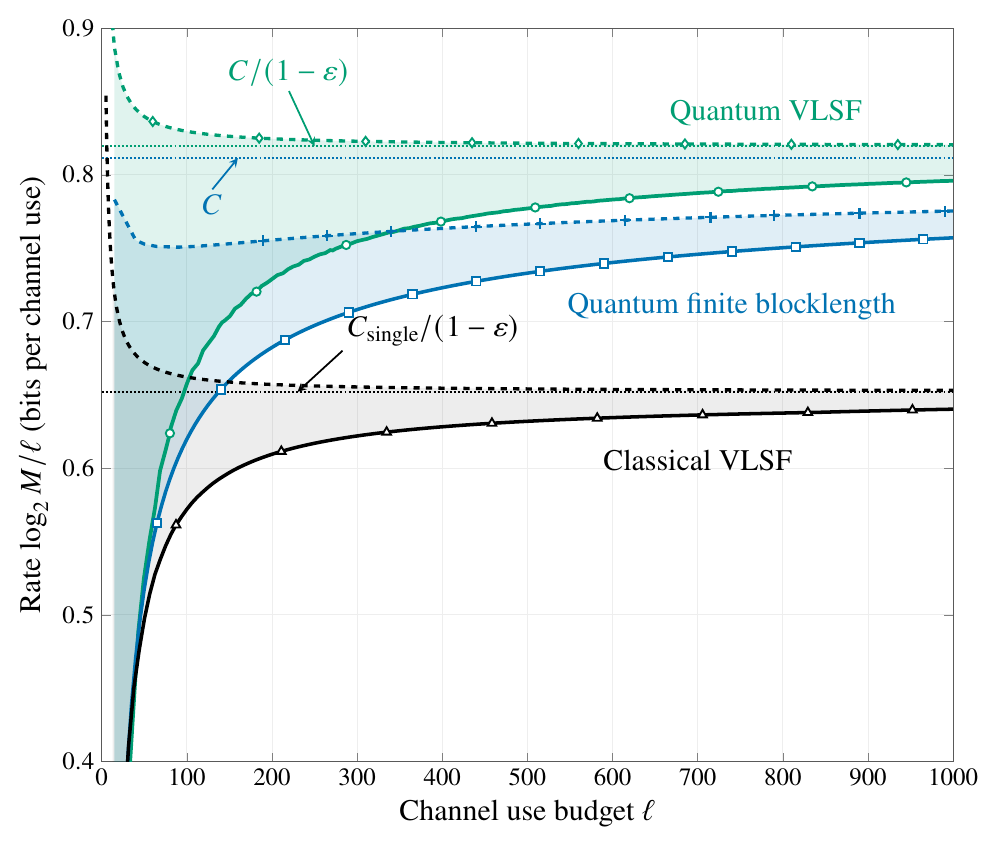}
    \caption{Achievable rates and converse bounds for the binary pure-state CQ channel \eqref{eq:c_q_ch_pure} with $p=1/4$ and average error constraint $\varepsilon=0.01$.
    Solid curves give finite-length achievable guarantees, dashed curves give converses, and dotted lines mark the asymptotic rates.
    Shaded regions lie between the corresponding achievability and converse curves.
    Green denotes quantum VLSF (this work), blue denotes fixed-length quantum coding \cite{tomamichel2015second}, and black denotes classical VLSF with per-state measurements.
    The fixed-length curves use a deterministic blocklength equal to the budget, whereas the VLSF curves use an expected-length constraint.}
    \label{fig:rate-comparison}
\end{figure}

We investigate whether similar gains hold for memoryless classical--quantum (CQ) channels.
CQ channels generalize classical channels by mapping each classical input symbol to a quantum output state, recovering classical channels when the output states commute \cite{watrous2018theory,wilde2013quantum}.
Their capacity $C$ is the maximum Holevo information over the input distribution, which is achievable by coding across channel uses and jointly measuring the outputs \cite{hausladen1996capacity,holevo1998capacity}.
For fixed-blocklength coding, the second-order limit is characterized by a channel dispersion that governs the square-root correction to the number of transmitted information bits, analogous to the classical case \cite{tomamichel2015second}.
These results leave open whether VLSF coding can eliminate this correction while attaining the fixed-error first-order rate $C/(1-\varepsilon)$.

In this work, we answer this question affirmatively for binary pure-state CQ channels by constructing a VLSF coding scheme with zero dispersion.
The achievability scheme is based on random coding and on sequential type measurements \cite{wilde2013quantum} on disjoint blocks of channel outputs, where the resulting post-measurement states are retained for joint decoding.
The type-measurement outcomes can be used to explicitly upper-bound the codebook-averaged error of a pretty-good measurement \cite{hausladen1994pretty} applied to these states, allowing the receiver to stop once this bound meets the target error probability.
To reach this stopping threshold efficiently, blocklengths are chosen adaptively based on the remaining decoding requirement, yielding only a logarithmic overhead in the expected transmission length.
Together with a converse bound, this establishes the optimal fixed-error first-order rate $C/(1-\varepsilon)$ with only a logarithmic correction to the number of information bits, yielding zero dispersion.

The rest of the paper is organized as follows.
Section \ref{sec:problem-setting} defines the problem, and Section \ref{sec:main-results} summarizes the main results.
Sections \ref{sec:achievability} and \ref{sec:converse} present the achievability and converse bounds, respectively.
Section \ref{sec:conclusion} concludes the paper and discusses directions for future work.

\section{Problem Setting}
\label{sec:problem-setting}
We consider a memoryless binary pure-state classical--quantum channel \cite{simeone2026classical,watrous2018theory,wilde2013quantum}
\begin{equation}
    \label{eq:c_q_ch_pure}
    W:x\mapsto\rho_x = \ket{\psi_x}\bra{\psi_x},
    \qquad x\in\{0,1\},
\end{equation}
with overlap parameter $c=|\braket{\psi_0|\psi_1}|\in(0,1)$.
Without loss of generality, after a common unitary transformation of the output states, we write the state of the system produced by the channel as
\begin{equation}
    \ket{\psi_x} = \sqrt{1 - p}\ket{0} + (-1)^x\sqrt{p}\ket{1}, \text{ with } p = \frac{1 - c}{2}.
\end{equation}

Using the channel $W$, the sender wishes to communicate a classical message $J$ uniformly distributed over the set $\{1,\ldots,M\}$ using a VLSF code.
For each message $j$, the encoder specifies an infinite binary sequence $x(j)=(x_1(j),x_2(j),\ldots)$ and, at channel use $n$, provided transmission has not stopped, the sender transmits $x_n(J)\in\{0,1\}$.
The receiver may store the channel outputs $\{ \ket{\psi_{x_i(J)}}\}^n_{i=1}$ and perform joint measurements on any subset of them, retaining the post-measurement states for further processing.
Based on such measurement outcomes and private randomization, the receiver decides whether to continue receiving outputs or send a feedback signal to stop transmission.
In the latter case, the receiver produces an estimate $\widehat J$ at channel use $N$.

An $(\ell,M,\varepsilon)$ VLSF code satisfies the expected length and error requirements
\begin{equation}
    \label{eq:constraints}
    \mathbb E[N] \leq \ell
    \text{ and }
    \Pr[\widehat J \neq J] \leq \varepsilon.
\end{equation}
Let $M^*(\ell,\varepsilon)$ denote the largest message-set size achievable under these constraints.
We seek to characterize $\log M^*(\ell,\varepsilon)$ as the expected length requirement $\ell\to\infty$ for a fixed error probability $\varepsilon\in(0,1)$.

\section{Main Results}
\label{sec:main-results}

Our main result is as follows.

\begin{theorem}
    \label{thm:main}
    For every fixed error probability $\varepsilon\in(0,1)$ and average length constraint $\ell$, the largest message-set size $M^*(\ell,\varepsilon)$ of a VLSF code satisfies
    \begin{equation}
        \label{eq:vlsf_rate}
        \log M^*(\ell,\varepsilon) = \frac{\ell C}{1 - \varepsilon} + O(\log\ell),
    \end{equation}
    where $C=h_2(p)$ is the Holevo capacity and $h_2(\cdot)$ is the binary entropy function.
\end{theorem}

It is useful to compare \eqref{eq:vlsf_rate} with counterpart results from fixed-blocklength quantum coding \cite{tomamichel2015second} and classical VLSF coding applied to the classical channel induced by optimized individual-output measurements \cite{polyanskiy2011feedback}.

Fixed-blocklength quantum coding attains the Holevo capacity $C$ but generally incurs a square-root finite-length correction.
Specifically, for a fixed blocklength $\ell$, the maximum message-set size achievable without feedback satisfies \cite[Theorem 4]{tomamichel2015second}
\begin{equation}
    \label{eq:finite_block_length}
    \log M_{\mathrm{fixed}}^*(\ell, \varepsilon) = \ell C + \sqrt{\ell V}\,\Phi^{-1}(\varepsilon) + O(\log \ell),
\end{equation}
where $\Phi$ is the standard normal cumulative distribution function and $V=p(1-p)\bigl(\log((1-p)/p)\bigr)^2$ is the channel dispersion.
The rate $\log M_{\mathrm{fixed}}^*(\ell,\varepsilon)/\ell$ therefore approaches $C$ with a correction of order $1/\sqrt{\ell}$, which can be substantial at short blocklengths.

A comparison between explicit finite-length achievability and converse bounds \cite[Propositions 14 and 5]{tomamichel2015second} for fixed blocklength with bounds to be derived in this paper (see Propositions \ref{thm:achievability} and \ref{thm:converse}) can be found in Figure \ref{fig:rate-comparison} for a CQ channel with parameter $p=1/4$ and fixed average error probability $\varepsilon=0.01$.
As shown in the figure, the square-root penalty of finite-blocklength coding results in a slower convergence of the rate towards the capacity as compared to the proposed quantum VLSF code.

As detailed in Section \ref{sec:achievability}, the quantum VLSF code used to achieve the message-set size in \eqref{eq:vlsf_rate} in Theorem \ref{thm:main} requires joint measurements across multiple states.
A simpler alternative is to measure each state $\ket{\psi_{x_n(j)}}$ individually, and apply classical VLSF coding \cite{polyanskiy2011feedback} to the induced classical channel.

While the resulting VLSF scheme has zero dispersion \cite{polyanskiy2011feedback}, this conversion can lose information available to joint quantum decoding and it leads to a lower asymptotic coding rate.
In fact, for the binary pure-state CQ channel, the largest individual-measurement capacity is $C_{\mathrm{single}}=1-h_2(q)<C$, where $q=(1-\sqrt{1-c^2})/2$, which is attained by uniform inputs and the equal-prior Helstrom measurement \cite[Sec. 7 and App.
B]{shoradaptive}.
Classical VLSF coding then approaches $C_{\mathrm{single}}/(1-\varepsilon)$ with an $O(\log\ell/\ell)$ rate correction \cite{polyanskiy2011feedback}.
As shown in Figure \ref{fig:rate-comparison}, the square-root penalty disappears, but the first-order rate is smaller than the quantum VLSF limit $C/(1-\varepsilon)$.

Overall, Figure~\ref{fig:rate-comparison} shows that the proposed quantum VLSF scheme provides substantially higher achievable rates than the fixed-blocklength coding and individual-measurement VLSF schemes.

\section{Quantum VLSF Coding}
\label{sec:achievability}
\begin{figure*}[t]
    \centering
    \resizebox{0.9\linewidth}{!}{
\begin{tikzpicture}[
    x=1cm,y=1cm,line width=0.65pt,font=\small,
    >={Stealth[length=3.5pt,width=2.7pt]},
    state/.style={draw,rounded corners=1.5pt,font=\footnotesize,minimum width=0.50cm,minimum height=0.56cm,inner sep=1pt,fill=black!3},
    operation/.style={draw,rounded corners=2pt,minimum width=1.15cm,minimum height=0.48cm,inner sep=2pt,fill=blue!4},
    decision/.style={draw=orange!65!black,text=orange!65!black,rounded corners=2pt,minimum width=1.28cm,minimum height=0.44cm,inner sep=2pt,fill=orange!10},
    quantum/.style={->,shorten >=1pt,draw=blue!50!black},
    classical/.style={->,shorten >=1pt},
    rowlabel/.style={font=\footnotesize,anchor=east,text=black!70},
    smalllabel/.style={font=\footnotesize,fill=white,inner sep=2pt}
]
\node[font=\footnotesize,text=black!70] at (1.1,0.50) {Input sequence};
\node (input) at (1.1,0) {$x(J)$};
\node[operation,minimum width=0.95cm,minimum height=0.62cm,fill=white] (channel) at (3.25,0) {$W$};
\node[font=\footnotesize,text=black!70] at (3.25,0.50) {CQ channel};
\draw[classical] (input.east) -- (channel.west);
\foreach \x/\b/\id in {5.0/0/1,5.6/1/2,6.2/0/3,6.8/0/4,8.1/1/5,8.7/0/6,9.3/1/7,11.6/0/8,12.2/1/9} {
    \node[state] (state\id) at (\x,0) {$\ket{\psi_{\b}}$};
}
\draw[quantum] (channel.east) -- (state1.west);
\node at (10.35,0.16) {$\cdots$};
\node[font=\footnotesize,text=black!70] at (5.9,0.50) {Block 1};
\node[font=\footnotesize,text=black!70] at (8.7,0.50) {Block 2};
\node[font=\footnotesize,text=black!70] at (11.9,0.50) {Block $T$};
\draw[decorate,decoration={brace,mirror,amplitude=4pt}] (4.73,-0.38) -- (7.07,-0.38);
\draw[decorate,decoration={brace,mirror,amplitude=4pt}] (7.83,-0.38) -- (9.57,-0.38);
\draw[decorate,decoration={brace,mirror,amplitude=4pt}] (11.33,-0.38) -- (12.47,-0.38);
\node[rowlabel,text=blue!50!black] at (5.00,-1.10) {Type measurement};
\node[rowlabel] at (5.00,-1.82) {Type outcome};
\node[rowlabel,text=orange!65!black] at (5.00,-2.50) {Stopping criterion};
\foreach \x/\t/\n in {5.9/1/4,8.7/2/3,11.9/T/2} {
    \node[operation,draw=blue!50!black,text=blue!50!black] (type\t) at (\x,-1.10) {$\Lambda_{\n}$};
    \draw[quantum] (\x,-0.60) -- (type\t.north);
    \node (outcome\t) at (\x,-1.82) {$K_{\t}$};
    \draw[classical] (type\t.south) -- (outcome\t.north);
    \node[decision] (test\t) at (\x,-2.50) {Stop?};
    \draw[classical] (outcome\t.south) -- (test\t.north);
}
\draw[draw=blue!50!black] (type1.east) -- (7.40,-1.10) -- (7.40,0.95);
\draw[draw=blue!50!black] (type2.east) -- (9.97,-1.10) -- (9.97,0.95);
\draw[draw=blue!50!black] (typeT.east) -- (13.25,-1.10) -- (13.25,0.95);
\node[font=\scriptsize,anchor=south,inner sep=0.5pt,text=blue!50!black] at (6.95,-1.00) {$\ket{\phi_1}$};
\node[font=\scriptsize,anchor=south,inner sep=0.5pt,text=blue!50!black] at (9.62,-1.00) {$\ket{\phi_2}$};
\node[font=\scriptsize,anchor=south,inner sep=0.5pt,text=blue!50!black] at (12.87,-1.00) {$\ket{\phi_T}$};
\node[font=\footnotesize,text=blue!50!black] at (10.10,1.24) {Stored post-measurement states};
\node[operation,minimum width=1.2cm,minimum height=0.72cm] (pgm) at (14.13,0.95) {PGM};
\draw[quantum] (7.40,0.95) -- (pgm.west);
\fill[blue!50!black] (9.97,0.95) circle (1.25pt);
\fill[blue!50!black] (13.25,0.95) circle (1.25pt);
\node (estimate) at (15.40,0.95) {$\widehat J$};
\draw[classical] (pgm.east) -- (estimate.west);
\draw[classical] (test1.east) -- (7.53,-2.50) -- (7.53,0) -- (state5.west);
\draw[classical] (test2.east) -- (10.70,-2.50) -- (10.70,0) -- (state8.west);
\node[smalllabel] at (7.05,-2.24) {no};
\node[smalllabel] at (10.02,-2.24) {no};
\draw[classical] (testT.east) -- (14.13,-2.50) -- (pgm.south);
\node[smalllabel] at (13.35,-2.24) {yes};
\draw[classical] (testT.south) -- (11.9,-3.05) -- (1.1,-3.05) -- (input.south);
\node[smalllabel] at (7.2,-3.05) {STOP feedback};
\end{tikzpicture}}
    \caption{Illustration of the proposed quantum VLSF coding scheme.
    The sender transmits the codeword sequentially until receiving a STOP message.
    The receiver performs type measurements on successive blocks and retains the post-measurement states.
    Based on the type outcomes, it either collects another block or sends STOP and decodes using a joint pretty-good measurement (PGM).}
    \label{fig:scheme}
\end{figure*}
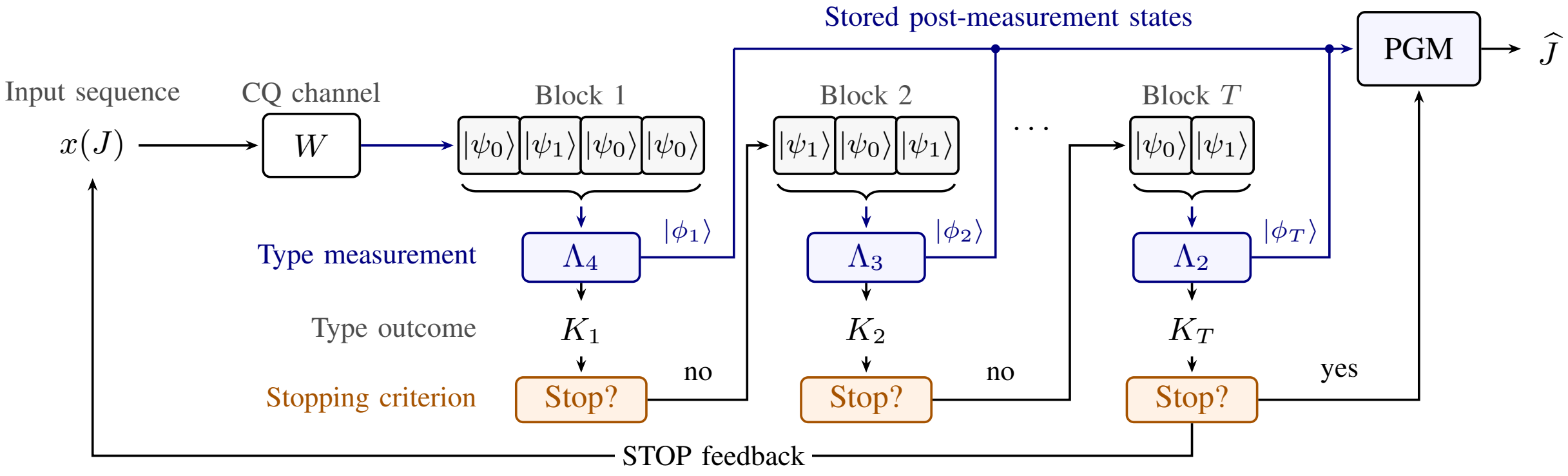
In this section we present the achievability result by first outlining the VLSF code construction and then developing the technical ingredients needed to bound its decoding error and expected transmission length.

\subsection{Overview}

A random binary codebook $\mathcal C=\{x(j)\}_{j=1}^M$ is drawn with i.i.d. uniform bits, known to both sender and receiver.
As discussed in Section \ref{sec:main-results}, to communicate message $j$, the sender transmits $x(j)$ sequentially until receiving a STOP signal.

As illustrated in Figure \ref{fig:scheme}, the receiver collects the channel outputs in successive disjoint blocks.
Write $n_t$ for the length of block $t$ in channel uses, and $N_t=\sum_{i=1}^t n_i$ for the number of channel uses up to that block, with $N_0=0$.
Accordingly, for message $j$, block $t$ contains the inputs
\begin{equation}
    x^{(t)}(j) = \bigl(x_{N_{t - 1} + 1}(j),\ldots,x_{N_t}(j)\bigr),
\end{equation}
and the corresponding output state is
\begin{equation}
    \label{eq:block-output}
    \ket{\psi_{x^{(t)}(j)}} = \bigotimes_{i = N_{t - 1} + 1}^{N_t}\ket{\psi_{x_i(j)}}.
\end{equation}

After receiving a block of length $n_t$, the receiver performs a type measurement \cite{wilde2013quantum}, records the outcome $K_t\in\{0,\dots,n_t\}$, and stores the resulting post-measurement state (see, e.g., \cite{simeone2026classical}).
This measurement consists of $n_t+1$ orthogonal projectors, one for each possible number of ones out of $n_t$ bits.
Specifically, outcome $K_t=k$ projects the block onto the subspace spanned by computational-basis strings containing exactly $k$ ones.
Since this measurement reveals their number without identifying their positions, as shown in Section \ref{sec:type-measurement}, the post-measurement state preserves the message-dependent relative phases within that subspace.
In particular, measurement outcome $K_t$ leaves the state of block $t$ in a subspace of dimension $\binom{n_t}{K_t}$, so the joint state retained after $t$ blocks lies in a subspace of dimension
\begin{equation}
    \label{eq:accumulated_dimension}
    D_t = \prod_{i = 1}^t\binom{n_i}{K_i} = \prod_{i = 1}^{t}d_{n_i,K_i},\quad \text{ with } D_0 = 1.
\end{equation}

Based on the measurement outcomes up to block $t$, the receiver either collects another block, or sends a STOP signal and decodes by applying a pretty-good measurement (PGM) \cite{hausladen1994pretty} jointly to all stored states.
If stopping occurs after block $T$, the total number of channel uses is $N=N_T=\sum_{t=1}^T n_t$.

For any given sequence of blocklengths and type outcomes, Section \ref{sec:pgm} shows that, averaged over the random codebook, the squared overlap between joint post-measurement states associated with distinct messages $j\in\{1,\dots,M\}$ is $1/D_t$, and the PGM decoding error is at most $(M-1)/D_t$.
Thus, continuing until the inequality $D_t\geq(M-1)/\delta$ is satisfied ensures a codebook-averaged error of at most $\delta\in(0,1)$.
In Section \ref{sec:adaptive-blocks} we define a policy to determine the blocklengths so that this threshold is reached with a small expected number of channel uses.

\subsection{ Analysis: Type Measurement}
\label{sec:type-measurement}

To simplify notation, henceforth we suppress the block and message indices, writing $n$ for the blocklength, $x^n=(x_1,\ldots,x_n)$ for its input sequence and $\ket{\psi_{x^n}}$ for the corresponding output state in \eqref{eq:block-output}.
Furthermore, for a computational-basis string $v\in\{0,1\}^n$, write $\ket v=\ket{v_1}\otimes\cdots\otimes\ket{v_n}$ and let $|v|=\sum_{i=1}^n v_i$ denote its Hamming weight.
The type class with $k$ ones is \cite{wilde2013quantum}
\begin{equation}
    \mathcal T_{n,k} = \{v\in\{0,1\}^n:|v| = k\},
\end{equation}
which contains $|\mathcal T_{n,k}|=d_{n,k}=\binom{n}{k}$ bit strings.
The type measurement $\Lambda_n=\{\Pi_{n,k}\}_{k=0}^n$ consists of the projectors \cite{wilde2013quantum}
\begin{equation}
    \label{eq:type_measurement}
    \Pi_{n,k} = \sum_{v\in\mathcal T_{n,k}}\ket v\bra v.
\end{equation}
Accordingly, an outcome $k$ leaves states supported on basis strings containing exactly $k$ ones unchanged.

Expanding the state $\ket{\psi_{x^n}}$ in \eqref{eq:block-output} in the computational basis gives
\begin{equation}
    \label{eq:n_block_ch_output}
    \ket{\psi_{x^n}} = \sum_{v\in\{0,1\}^n}\sqrt{p^{|v|}(1 - p)^{n - |v|}}\,(-1)^{x^n\cdot v}\ket v,
\end{equation}
where $x^n\cdot v=\sum_{i=1}^n x_i v_i$.
Hence, the probability of outcome $k$ is (see, e.g., \cite{simeone2026classical})
\begin{equation}
    \label{eq:type_meas_prob}
    q_{n,k} = \|\Pi_{n,k}\ket{\psi_{x^n}}\|^2 = d_{n,k}p^k(1 - p)^{n - k},
\end{equation}
with $d_{n,k}=\binom{n}{k}$, and the post-measurement state is
\begin{equation}
    \ket{\phi_{x^n,k}} = \frac{\Pi_{n,k}\ket{\psi_{x^n}}}{\sqrt{q_{n,k}}} = \frac{1}{\sqrt{d_{n,k}}}\sum_{v\in\mathcal T_{n,k}}(-1)^{x^n\cdot v}\ket v.
\end{equation}
Thus, the outcome $K$ has distribution \eqref{eq:type_meas_prob}, corresponding to $\mathrm{Bin}(n,p)$ independently of the input, while the post-measurement state still depends on the input $x^n$ through its phases.
The next proposition quantifies the overlap between such states under uniformly random inputs $X^n$.

\begin{proposition}
    \label{prop:post-measurement-type}
    Fix $n\geq1$ and $k\in\{0,\ldots,n\}$.
    Let $X^n$ and $\tilde X^n$ be independent and uniformly distributed on the set $\{0,1\}^n$ of all $n$-bit binary strings, and let $K$ and $\tilde K$ denote the measurement outcomes of their respective output blocks $\ket{\psi_{{X}^n}}$ and $\ket{\psi_{\tilde{X}^n}}$.
    Then the expected squared overlap between the corresponding post-measurement states $\ket{\phi_{X^n,k}}$ and $\ket{\phi_{\tilde{X}^n,k}}$ is given by
    \begin{equation}
        \mathbb E\!\left[|\braket{\phi_{X^n,k}|\phi_{\tilde X^n,k}}|^2\,\middle|\,K = \tilde K = k\right] = \frac{1}{d_{n,k}}.
    \end{equation}
\end{proposition}

The single-block overlap result in Proposition \ref{prop:post-measurement-type} extends to multiple blocks.
For a measurement history $H_t=(n_1,K_1,\ldots,n_t,K_t)$, write $D_t=\prod_{s=1}^t d_{n_s,K_s}$, which corresponds to \eqref{eq:accumulated_dimension}.
For the history $H_t=h_t=(n_1,k_1,\ldots,n_t,k_t)$, the joint post-measurement state for message $j$ is
\begin{equation}
    \label{eq:joint_state}
    \ket{\Phi_j^{(t)}} = \bigotimes_{s = 1}^t\ket{\phi_{x^{(s)}(j),k_s}}.
\end{equation}

Applying Proposition \ref{prop:post-measurement-type} to each block and using independence across disjoint blocks gives, for $j\neq j'$, the equality
\begin{equation}
    \label{eq:overlap_over_blocks}
    \mathbb E_{\mathcal C}\!\left[|\braket{\Phi_j^{(t)}|\Phi_{j'}^{(t)}}|^2\,\middle|\,H_t = h_t\right] = \prod_{s = 1}^t\frac{1}{d_{n_s,k_s}} = \frac{1}{D_t}.
\end{equation}

\subsection{Analysis: Probability of Error}
\label{sec:pgm}
The overlap identity \eqref{eq:overlap_over_blocks} quantifies how well separated the post-measurement states are on average over the random codebook.
To translate this separation into reliable decoding, we use a PGM \cite{hausladen1994pretty} to distinguish the candidate states $\{\ket{\Phi_j^{(t)}}\}_{j=1}^M$ in \eqref{eq:joint_state} for a fixed codebook $\mathcal C$, and bound its decoding error in terms of their overlaps.

Following the standard PGM construction \cite{hausladen1994pretty}, define the frame operator
\begin{equation}
    F_t = \sum_{j = 1}^M\ket{\Phi_j^{(t)}}\bra{\Phi_j^{(t)}}.
\end{equation}
The PGM consists of the POVM elements
\begin{equation}
    \label{eq:pgm-effects}
    E_{j,t} = F_t^{-1/2}\ket{\Phi_j^{(t)}}\bra{\Phi_j^{(t)}}F_t^{-1/2},\qquad j = 1,\ldots,M,
\end{equation}
The operator $E_{\perp,t}=I-\sum_{j=1}^M E_{j,t}$ completes the POVM $\{ E_{j,t}\}_{j\in\{1,\dots,M,\perp\}}$.
The additional outcome $\perp$ has probability zero for all candidate states $\{\ket{\Phi_j^{(t)}}\}^M_{j=1}$.

Let $\widehat J$ denote the message outcome of the PGM if applied after block $T$.
Since every message induces the same distribution of measurement histories, conditioning on $H_T=h_T$ leaves the message uniformly distributed for any fixed codebook $\mathcal C$.
Therefore, when $J=j$, the PGM returns $j'$ with probability $\bra{\Phi_j^{(T)}}E_{j',T}\ket{\Phi_j^{(T)}}$, and its conditional average error for codebook $\mathcal C$ is
\begin{equation}
    \begin{aligned}
        P_{\mathrm e}^{\mathrm{PGM}}(\mathcal C,h_T) &:= \Pr[\widehat J \neq J \mid \mathcal C,H_T = h_T] \\
        &= 1 - \frac{1}{M}\sum_{j = 1}^M\bra{\Phi_j^{(T)}}E_{j,T}\ket{\Phi_j^{(T)}}.
    \end{aligned}
\end{equation}

The following proposition bounds the average error probability using Proposition \ref{prop:post-measurement-type} and the connection between the PGM performance and squared overlaps \cite[Eq. (10)]{montanaro2007distinguishability}.

\begin{proposition}
    \label{prop:decoding_error}
    Fix a terminal measurement history $h_T$ of positive probability and write $D(h_T)=\prod_{s=1}^T d_{n_s,k_s}$.
    Under the i.i.d. uniform random-codebook construction, with blocklengths chosen using only preceding type outcomes, the codebook-averaged conditional PGM error satisfies
    \begin{equation}
        \label{eq:pgm-history-error}
        \begin{aligned}
            &\mathbb E_{\mathcal C}\!\left[P_{\mathrm e}^{\mathrm{PGM}}(\mathcal C,h_T)\,\middle|\,H_T = h_T\right] \\
            &\leq \frac{1}{M}\sum_{j = 1}^M\sum_{j' \neq j}\frac{1}{D(h_T)} = \frac{M - 1}{D(h_T)}.
        \end{aligned}
    \end{equation}
    Thus, for $M\geq2$ and a target error $\delta\in(0,1)$, the stopping rule
    \begin{equation}
        \label{eq:dimension-stopping-rule}
        T = \inf\left\{t \geq 1:D_t \geq \frac{M - 1}{\delta}\right\}
    \end{equation}
    ensures, when $T$ is almost surely finite, a codebook-averaged error $\mathbb E_{\mathcal C,H_T}\!\left[P_{\mathrm e}^{\mathrm{PGM}}(\mathcal C,H_T)\right] \leq\delta$.
\end{proposition}

\subsection{Adaptive Blocklengths}
\label{sec:adaptive-blocks}
The preceding subsection establishes reliable decoding at the stopping block $T$ defined in \eqref{eq:dimension-stopping-rule}.
We now choose the blocklengths to reach this threshold with a small expected number of channel uses.

Denote the logarithm of the accumulated dimension \eqref{eq:accumulated_dimension} as $A_t=\log D_t$ and the logarithm of the decoding threshold in \eqref{eq:dimension-stopping-rule} as
\begin{equation}
    \label{eq:decoding_threshold}
    a = \log\frac{M - 1}{\delta}.
\end{equation}
The stopping rule \eqref{eq:dimension-stopping-rule} can thus be equivalently expressed as $T=\inf\{t\geq1:A_t\geq a\}$.
After block $t$, we define the residual $r_t=(a-A_t)_+$ as the additional log-dimension needed to reach the decoding threshold.
The sequence $\{r_t\}_{t\geq0}$ is nonincreasing, with $r_0=a$ and $r_T=0$ when stopping occurs.

The proposed scheme chooses the next blocklength $n_{t+1}$ based on the current residual $r_t$, balancing progress toward the decoding threshold against overshoot.
To elaborate, note that a block of length $n$ contributes a random log-dimension increment
\begin{equation}
    R_n = \log\binom{n}{K},\text{ with } K\sim\mathrm{Bin}(n,p),
\end{equation}
with mean
\begin{equation}
    \mathbb E[R_n] = nC - H(K),
\end{equation}
where $H(K)$ is the entropy of the type outcome.

Given the inequality $H(K)\leq\log(n+1)$, choosing the blocklength $n\approx r/C$ would roughly match the remaining requirement $r$.
However, the increment is random, and any contribution beyond $r$ does not further reduce the residual.
We quantify this excess by the expected overshoot
\begin{equation}
    \label{eq:expected-overshoot-definition}
    e_n(r) = \mathbb E[(R_n - r)_+] = \sum_{k = 0}^n q_{n,k}\left(\log\binom nk - r\right)_+.
\end{equation}

For $r>1$, the proposed policy maximizes the expected log-dimension increment by choosing the largest block whose expected overshoot is at most one bit.
For $0<r\leq1$, it uses blocks of length two, which is the smallest length with a positive expected increment.
Overall, the receiver sets $n_{t+1}=n(r_t)$, where
\begin{equation}
    \label{eq:block_policy}
    n(r) = \begin{cases}
        \max\{n\in\mathbb N:n \geq 2,\ e_n(r) \leq 1\}, & r > 1, \\
        2, & 0 < r \leq 1.
    \end{cases}
\end{equation}

The following lemma shows that this policy reaches the threshold with only a logarithmic overhead relative to the ideal length $a/C$.

\begin{lemma}[Expected transmission length]
    \label{lem:expected-length}
    Fix $p\in(0,1/2)$ and let $C=h_2(p)$.
    For every $\zeta>0$, there exists a finite constant $B_{p,\zeta}$, depending only on $p$ and $\zeta$, such that the adaptive block policy \eqref{eq:block_policy} reaches every threshold $a>0$ with an expected number of channel uses satisfying
    \begin{equation}
        \label{eq:main_text_bound_ch_uses}
        \mathbb E[N] \leq \frac{a + (1 + \zeta)\log(1 + a) + B_{p,\zeta}}{C}.
    \end{equation}
    In particular, the constant is independent of $a$, $M$, and $\delta$ when $a=\log((M-1)/\delta)$.
\end{lemma}

\subsection{Fixed-Error Achievability}
\label{sec:fixed-error-achievability}
We now modify the block-based scheme, which achieves average error at most $\delta$, to meet a prescribed average error constraint $\varepsilon$ and expected-length constraint $\ell$ in \eqref{eq:constraints}.
Choose $0<\delta<\varepsilon$ and let the receiver stop before transmission with probability
\begin{equation}
    q_0 = \frac{\varepsilon - \delta}{1 - \delta},
\end{equation}
outputting a fixed message.
Otherwise, it runs the block-based scheme.
This initial decision is independent of the message and requires no shared randomness.
The following proposition shows that, with suitable choices of $\delta$ and $M$, the modified scheme meets both the error and expected-length constraints.

\begin{proposition}[Fixed-error achievability]
    \label{thm:achievability}
    Fix $p\in(0,1/2)$, $\varepsilon\in(0,1)$, and $\zeta>0$, and let $C=h_2(p)$.
    There exists a finite threshold $\ell_0$, depending only on $p$, $\varepsilon$, and $\zeta$, such that, for every $\ell\geq\ell_0$, the modified scheme has expected length at most $\ell$, average error at most $\varepsilon$, and message size $M$ satisfying
    \begin{equation}
        \label{eq:fixed-error-achievability}
        \log M \geq \frac{\ell C}{1 - \varepsilon} - (2 + \zeta)\log\ell - \frac{C}{1 - \varepsilon} - 1.
    \end{equation}
    Consequently, the same lower bound holds for $\log M^*(\ell,\varepsilon)$.
\end{proposition}

\section{Converse}
\label{sec:converse}
We now bound the message size achievable by any stop-feedback code in the model of Section \ref{sec:problem-setting}.
In this section, the letter $N$ denotes the total number of channel uses of an arbitrary admissible code.
The receiver may retain quantum memory and use arbitrary causal measurements.
The argument follows the standard information-accounting approach to quantum feedback \cite{bowen2005feedback}, combining a bound on the information gained per channel use with Fano's inequality.

\begin{proposition}
    \label{thm:converse}
    Every stop-feedback code with $M\geq2$, finite expected length, and average error $P_{\mathrm e}=\Pr[\widehat J\neq J]$ satisfies
    \begin{equation}
        \label{eq:converse-fano}
        \log M \leq C\mathbb E[N] + h_2(P_{\mathrm e}) + P_{\mathrm e}\log(M - 1).
    \end{equation}
    Consequently, if $\mathbb E[N]\leq\ell$ and $P_{\mathrm e}\leq\varepsilon<1$, then we have the inequality
    \begin{equation}
        \label{eq:finite-length-converse}
        \log M \leq \frac{C\ell + 1}{1 - \varepsilon}.
    \end{equation}
\end{proposition}

Each additional output increases the receiver's information about $J$ by at most $C$, even in the presence of quantum memory.
In Appendix \ref{app:converse}, we prove the finite-horizon bound
\begin{equation}
    I(J;\mathsf R_m) \leq C\mathbb E[\min\{N,m\}],
\end{equation}
where $\mathsf R_m$ contains the receiver's classical record, quantum memory, and any final estimate after at most $m$ channel uses.
Applying Fano's inequality and letting $m\to\infty$ yields the proposition.
Combining \eqref{eq:finite-length-converse} with the achievability bound \eqref{eq:fixed-error-achievability} proves Theorem \ref{thm:main}.

\section{Conclusion}
\label{sec:conclusion}
We established zero dispersion for variable-length stop-feedback coding over binary pure-state CQ channels, extending the classical VLSF scaling to this class of channels.
Specifically, we presented a VLSF coding scheme whose achievable rate approaches $C/(1-\varepsilon)$ with an $O(\log\ell/\ell)$ penalty, together with a converse establishing the optimality of this first-order limit.
The proposed construction is tailored to the specific structure of binary pure-state CQ channels. Extending the results to larger input alphabets and mixed output states would require different measurement and stopping strategies, and it constitutes a natural direction for future work.

\section{Acknowledgements}
M.
Zecchin gratefully acknowledges the support of the Joint EDHEC/EURECOM Lab on Quantum Technologies for Information and Communication.
The work of O.
Simeone was supported by an Open Fellowship of the EPSRC (EP/W024101/1), by the EPSRC (EP/X011852/1), and by the European Union (ERC, CONTRACT, 101198347).

\section{AI Use Statement}
OpenAI's ChatGPT (GPT-6.1) was used to assist in developing the mathematical arguments underlying the main result. The authors reviewed and verified the resulting arguments and take full responsibility for the correctness and content of the manuscript.
\bibliographystyle{IEEEtran}
\bibliography{references}
\appendices

\onecolumn
\section{Proof of Proposition \ref{prop:post-measurement-type}}
\label{app:post-measurement-type}
Fix $n\geq1$ and $k\in\{0,\ldots,n\}$.
For a uniformly distributed input sequence $X^n$, the normalized post-measurement state is
\begin{equation}
    \ket{\phi_{X^n,k}} = \frac{1}{\sqrt{d_{n,k}}}\sum_{v\in\mathcal T_{n,k}}(-1)^{X^n\cdot v}\ket v.
\end{equation}
Expanding its density operator gives
\begin{equation}
        \mathbb E_{X^n}\!\left[\ket{\phi_{X^n,k}}\bra{\phi_{X^n,k}}\right]= \frac{1}{d_{n,k}}\sum_{v,w\in\mathcal T_{n,k}}\mathbb E_{X^n}\!\left[(-1)^{X^n\cdot(v - w)}\right]\ket v\bra w.
\end{equation}
Since $X^n$ is uniform on $\{0,1\}^n$, its coordinates are independent uniform bits. Consequently,
\begin{equation}
    \mathbb E_{X^n}\!\left[(-1)^{X^n\cdot(v - w)}\right] = \prod_{i = 1}^n\frac{1 + (-1)^{v_i - w_i}}{2} = \begin{cases}
        1, & v = w, \\
        0, & v \neq w.
    \end{cases}
\end{equation}
We conclude that
\begin{equation}
    \mathbb E_{X^n}\!\left[\ket{\phi_{X^n,k}}\bra{\phi_{X^n,k}}\right] = \frac{1}{d_{n,k}}\sum_{v\in\mathcal T_{n,k}}\ket v\bra v = \frac{\Pi_{n,k}}{d_{n,k}}.
\end{equation}

For the overlap identity, use the independence of $X^n$ and $\tilde X^n$ together with $|\braket{u|v}|^2=\operatorname{Tr}[\ket u\bra u\ket v\bra v]$ to obtain
\begin{equation}
    \begin{aligned}
        \mathbb E_{X^n,\tilde X^n}\!\left[|\braket{\phi_{X^n,k}|\phi_{\tilde X^n,k}}|^2\right]
        &= \operatorname{Tr}\!\left[\begin{aligned}
            &\mathbb E_{X^n}\!\left[\ket{\phi_{X^n,k}}\bra{\phi_{X^n,k}}\right] \times\mathbb E_{\tilde X^n}\!\left[\ket{\phi_{\tilde X^n,k}}\bra{\phi_{\tilde X^n,k}}\right]
        \end{aligned}\right] \\
        &= \operatorname{Tr}\!\left[\left(\frac{\Pi_{n,k}}{d_{n,k}}\right)^2\right] = \frac{1}{d_{n,k}},
    \end{aligned}
\end{equation}
where we used $\Pi_{n,k}^2=\Pi_{n,k}$ and $\operatorname{Tr}\Pi_{n,k}=d_{n,k}$.

Finally, $\Pr[K=k\mid X^n=x]=q_{n,k}$ for every $x$, so conditioning on $K=k$ leaves $X^n$ uniform.
For two independent channel-output blocks, let $K$ and $\tilde K$ denote their type outcomes.
Their conditional joint outcome probability is $\Pr[K=k,\tilde K=k\mid X^n=x,\tilde X^n=\tilde x]=q_{n,k}^2$, independent of both inputs.
Conditioning on these outcomes therefore also preserves the independence and uniform distributions of $X^n$ and $\tilde X^n$, establishing the claimed conditional overlap identity.
\hfill$\square$

\section{Proof of Proposition \ref{prop:decoding_error}}
\label{app:decoding-error}
For normalized pure states with uniform prior probabilities, the standard PGM bound gives \cite[Eq.~(10)]{montanaro2007distinguishability}
\begin{equation}
    P_{\mathrm e}^{\mathrm{PGM}}(\mathcal C,h_T) \leq \frac{1}{M}\sum_{j = 1}^M\sum_{j' \neq j}|\braket{\Phi_j^{(T)}|\Phi_{j'}^{(T)}}|^2.
\end{equation}
The type-outcome probabilities are input-independent, and blocklengths depend only on preceding outcomes.
The history distribution is therefore independent of the codebook.
Averaging the bound conditional on $H_T=h_T$ and applying \eqref{eq:overlap_over_blocks} yields \eqref{eq:pgm-history-error}.

At every terminal history $h$, the stopping rule ensures $D(h)\geq(M-1)/\delta$, so the conditional codebook-averaged error is at most $\delta$.
If $T$ is almost surely finite, its terminal histories exhaust the probability space.
Thus, writing $\mathcal H_{\mathrm{term}}$ for the set of terminal histories,
\begin{equation}
    \begin{aligned}
        \mathbb E_{\mathcal C,H_T}\!\left[P_{\mathrm e}^{\mathrm{PGM}}(\mathcal C,H_T)\right]
        &= \sum_{h\in\mathcal H_{\mathrm{term}}}\Pr[H_T = h]\mathbb E_{\mathcal C}\!\left[P_{\mathrm e}^{\mathrm{PGM}}(\mathcal C,h)\,\middle|\,H_T = h\right] \leq \delta.
    \end{aligned}
\end{equation}
Consequently, some deterministic codebook has average error at most $\delta$.
Selecting this codebook leaves the expected length unchanged, since the stopping-time distribution is independent of the codebook.
\hfill$\square$

\section{Proof of Lemma \ref{lem:expected-length}}
\label{app:expected-length-analysis}

We prove that the blocklength policy in \eqref{eq:block_policy} reaches the decoding threshold $a=\log((M-1)/\delta)$ using an expected number of channel uses that satisfies
\begin{equation}
    \label{eq:expected-length-goal}
    \mathbb E[N] \leq \frac{a + (1 + \zeta)\log(1 + a) + B_{p,\zeta}}{C}
\end{equation}
for every fixed $\zeta>0$, where $B_{p,\zeta}$ is finite and independent of $a$.

We begin by relating a block's length to its expected log-dimension contribution.
For a fixed length $n$, let $K\sim\mathrm{Bin}(n,p)$ and $R_n=\log\binom{n}{K}$.
The type probability in \eqref{eq:type_meas_prob} gives

\begin{equation}
    -\log q_{n,K} = -R_n - K\log p - (n - K)\log(1 - p).
\end{equation}
Writing $\eta_n=H(K)$ and taking expectations, we obtain
\begin{equation}
    \label{eq:block-length-accounting}
    \mathbb E[R_n] = nC - \eta_n.
\end{equation}
Thus, a block of $n$ channel uses contributes $nC$ bits of expected log-dimension, less the entropy $\eta_n$ of its type outcome.

For the sequence of blocks $n_1,n_2,\dots$ generated by the policy \eqref{eq:block_policy} the equality above applies directly.
Specifically, let $Y_t=\log\binom{n_t}{K_t}$ denote the realized log-dimension increment in round $t$, and write
\begin{equation}
    A_t = \sum_{i = 1}^tY_i = \log D_t.
\end{equation}

Conditioned on the preceding measurement history $H_{t-1}$, the selected length $n_t$ is fixed and $K_t\sim\mathrm{Bin}(n_t,p)$.
Therefore, \eqref{eq:block-length-accounting} gives

\begin{equation}
    \label{eq:conditional-block-progress}
    \mathbb E[Y_t \mid H_{t - 1}] = n_tC - \eta_{n_t}.
\end{equation}

To bound the number of channel uses needed to accumulate the target log-dimension $a$, we track how each block reduces the current residual $r_t$.
Before termination, the residual evolves as

\begin{equation}
    r_{t + 1} = (r_t - Y_{t + 1})_+.
\end{equation}
An increment larger than $r_t$ completes transmission and produces an overshoot $(Y_{t+1}-r_t)_+$.
The expected overshoot, conditioned on history $H_t$, is denoted by $e_{n_{t+1}}(r_t)=\mathbb E[(Y_{t+1}-r_t)_+\mid H_t]$.
Using the identity $(r_t-Y_{t+1})_+=r_t-Y_{t+1}+(Y_{t+1}-r_t)_+$ and \eqref{eq:conditional-block-progress}, we obtain
\begin{equation}
    \label{eq:mean-residual-identity}
    r_t - \mathbb E[r_{t + 1} \mid H_t]  = Cn_{t + 1} - \eta_{n_{t + 1}} - e_{n_{t + 1}}(r_t),
    \qquad t < T.
\end{equation}

The identity \eqref{eq:mean-residual-identity} shows that the
expected reduction in the residual falls short of $Cn_{t+1}$
by the entropy of the type outcome $ \eta_{n_{t + 1}}$ and the expected overshoot $e_{n_{t + 1}}(r_t)$. While the latter is bounded by one bit per block by construction \eqref{eq:block_policy}, the former grows logarithmically with the blocklength. To establish the desired logarithmic overhead in the expected transmission length, we show that choosing the largest admissible blocklength ensures a sufficiently rapid decrease in the residual, thereby limiting the accumulation of both contributions.

We first establish the existence and monotonicity of the selected blocklength.
We then bound the type entropy in terms of the current residual and use the maximality of the selected length to bound the expected residual after the next block.
Finally, we combine these estimates in a potential inequality that accounts for progress and overhead together.
Summing this inequality bounds the cost while the residual is large; a separate completion argument bounds the remaining cost and yields \eqref{eq:expected-length-goal}.

\subsection{Existence and Monotonicity of the Selected Blocklength}
\label{sec:preliminary}
We first verify that the adaptive blocklength policy \eqref{eq:block_policy} selects a finite blocklength for every positive residual and that this length is nondecreasing in the residual.

For any residual $r>1$, the admissible set in \eqref{eq:block_policy} is nonempty and finite.
Indeed, the candidate $n=2$ is admissible because $R_2\in\{0,1\}$ and hence $e_2(r)=0$.
At the same time, $(R_n-r)_+\geq R_n-r$ and \eqref{eq:block-length-accounting} give
\begin{equation}
    \label{eq:admissible-length-bound}
    e_n(r) \geq nC - \eta_n - r \geq nC - \log(n + 1) - r\longrightarrow\infty
\end{equation}
as $n\to\infty$.
Thus, the largest admissible length exists.
Moreover, for a fixed residual $r$, the function $e_n(r)$ is nondecreasing in $n$.
This allows the largest admissible length to be found by a one-dimensional search.
Finally, since $e_n(r)$ is nonincreasing in $r$, the selected length $n(r)$ is nondecreasing for $r>1$.
For $0<r\leq1$, the policy selects $n(r)=2$.
Since every selected length is at least two, this extension preserves monotonicity on $(0,\infty)$.

\subsection{Type-Entropy Bound}

We bound the type-entropy term $\eta_{n_t}$ in \eqref{eq:mean-residual-identity} using a standard binomial entropy bound.
Specifically, by \cite[Corollary 1 and Eq. (7)]{adell2010sharp}, for every $n\geq1$, it holds
\begin{equation}
    \label{eq:sharp-type-entropy}
    \eta_n \leq \frac{1}{2}\log n + c_p,\qquad n \geq 1,
\end{equation}
where the finite constant
\begin{equation}
    \begin{aligned}
        c_p &= \frac{1}{2}\log\!\left(2\pi\mathrm e\,p(1 - p)\right) + \frac{1}{\ln2}\left(\frac{1}{12} + \frac{1}{2}\ln\!\bigl(p(1 - p)\bigr) + \frac{1}{6p(1 - p)}\right).
    \end{aligned}
\end{equation}
depends only on $p$.

We now use \eqref{eq:admissible-length-bound} to make the bound \eqref{eq:sharp-type-entropy} explicit in the residual $r$.
In particular, for $r>1$, the constraint $e_{n(r)}(r)\leq1$ and \eqref{eq:admissible-length-bound} imply $n(r)C\leq r+\log(n(r)+1)+1$.

Because $\log(n+1)+1$ grows sublinearly in $n$, there exists an integer $\tilde n\geq2$, depending only on $p$, such that
\begin{equation}
    \log(n + 1) + 1 \leq \frac{nC}{2},
    \qquad n \geq \tilde n.
\end{equation}
If $n(r)\geq\tilde n$, substituting this inequality into the preceding bound gives $n(r)C\leq r+n(r)C/2$, hence $n(r)\leq2r/C$.
Otherwise, $n(r)<\tilde n$.
For $0<r\leq1$, the policy selects $n(r)=2\leq\tilde n$.
Consequently, setting $D_p=\max\{\tilde n,2/C\}$ gives
\begin{equation}
    n(r) \leq D_p(1 + r),\qquad r > 0.
\end{equation}
Combining this with $\eta_n\leq\frac{1}{2}\log n+c_p$ gives the final entropy bound in terms of the logarithmic residual $\mathcal V(r)=\log(1+r)$ as
\begin{equation}
    \label{eq:selected-type-entropy}
    \eta_{n(r)} \leq \frac{1}{2}\mathcal V(r) + d_p,\qquad \text{where }\qquad d_p = c_p + \tfrac12\log D_p.
\end{equation}

\subsection{Contraction of the Logarithmic Residual}
We now show that the selected block makes substantial progress toward the decoding threshold. 

Fix a measurement history with current residual $r>1$, let $n=n(r)$, and denote the residual after the next block by $r'=(r-R_n)_+$. All expectations and probabilities in this subsection are conditional on the given measurement history. By \eqref{eq:mean-residual-identity}, we have
\begin{equation}
    \mathbb E[r'] = r - nC + \eta_n + e_n(r).
\end{equation}
Since the expected overshoot is bounded by one bit and the type entropy grows at most logarithmically with $r$, it remains to upper-bound the difference $r-nC$.

To this end, recall that the policy selects the largest blocklength for which the expected overshoot is at most one bit. Consequently,
\begin{equation}
    \label{eq:overshoot-maximality}
    e_n(r) \leq 1, \qquad e_{n + 1}(r) > 1.
\end{equation}
The second inequality implies that $(n+1)C$ cannot be much smaller than $r$. Indeed, if this were the case, the probability that $R_{n+1}$ exceeds $r$ would be sufficiently small for a block of length $n+1$ to satisfy the overshoot constraint, contradicting the maximality of $n$.

We make this argument precise using a concentration bound on the log-dimension increment $R_n$. Although $R_n=\log\binom{n}{K}$ is not a sum of independent random variables, it can be upper-bounded by the self-information of the underlying sequence of Bernoulli random variables.

Specifically, write $K=\sum_{i=1}^n V_i$, where $V_1,\ldots,V_n$ are i.i.d. $\mathrm{Bern}(p)$ random variables, and define
\begin{equation}
    Z_i = -V_i\log p - (1 - V_i)\log(1 - p), \qquad I_n = \sum_{i = 1}^n Z_i.
\end{equation}
By \eqref{eq:type_meas_prob}, we have
\begin{equation}
    \label{eq:self-information-inequality}
    R_n = I_n + \log q_{n,K} \leq I_n.
\end{equation}
Since the random variables $Z_i$ are independent, with mean $C$ and range of length $b_p=\log((1-p)/p)$, Hoeffding's inequality \cite{hoeffding1963probability} gives, for every $u>0$,
\begin{equation}
    \label{eq:self-information-tail}
    \Pr[R_n - nC \geq u] \leq \Pr[I_n - nC \geq u] \leq \exp\!\left(-\frac{2u^2}{nb_p^2}\right).
\end{equation}

Suppose first that $r>(n+1)C$. Since $R_{n+1}\leq n+1$, the overshoot is at most $n+1$ bits whenever it is positive. Applying \eqref{eq:self-information-tail} at blocklength $n+1$ with $u=r-(n+1)C$ gives
\begin{equation}
    1 < e_{n + 1}(r) \leq (n + 1)\Pr[R_{n + 1} > r] \leq (n + 1)\exp\!\left(-\frac{2(r - (n + 1)C)^2}{(n + 1)b_p^2}\right).
\end{equation}
Taking natural logarithms and rearranging yields
\begin{equation}
    \label{eq:selected-block-gap}
    r - nC \leq C + b_p\sqrt{\frac{(n + 1)\ln(n + 1)}{2}}.
\end{equation}
This bound also holds when $r\leq(n+1)C$, since then $r-nC\leq C$.

Substituting \eqref{eq:selected-block-gap}, \eqref{eq:selected-type-entropy}, and $e_n(r)\leq1$ into the expression for $\mathbb E[r']$ gives
\begin{equation}
    \label{eq:mean-residual-bound}
    \mathbb E[r'] \leq C + b_p\sqrt{\frac{(n + 1)\ln(n + 1)}{2}} + \frac{1}{2}\mathcal V(r) + d_p + 1.
\end{equation}
Since $n\leq D_p(1+r)$, the square-root term in \eqref{eq:mean-residual-bound} is at most a constant times $\sqrt{(1+r)\ln(1+r)}$, while the remaining terms grow at most logarithmically with $r$. Hence, for some constant $L_p>0$ depending only on $p$ and all sufficiently large $r$,
\begin{equation}
    \mathbb E[r'] \leq L_p\sqrt{(1 + r)\ln(1 + r)}.
\end{equation}
Thus, for sufficiently large $r$, the expected residual after one block is of order at most $\sqrt{r\ln r}$. Expressed in terms of the logarithmic residual $\mathcal V(r)=\log(1+r)$, this yields a contraction by a factor of one half, up to lower-order terms. Indeed, by Jensen's inequality,
\begin{equation}
    \label{eq:log-residual-contraction}
    \begin{aligned}
        \mathbb E[\mathcal V(r')] &\leq \log(1 + \mathbb E[r']) \\
        &\leq \log\!\left((1 + L_p)\sqrt{(1 + r)\ln(1 + r)}\right) \\
        &= \frac{1}{2}\mathcal V(r) + \frac{1}{2}\log\ln(1 + r) + g_p,
    \end{aligned}
\end{equation}
where $g_p=\log(1+L_p)$. Comparing \eqref{eq:log-residual-contraction} with \eqref{eq:selected-type-entropy}, we observe that the lower bound on the expected decrease in the logarithmic residual and the upper bound on the type entropy have the same leading term, namely $\frac{1}{2}\mathcal V(r)$.

\subsection{Final Expected-Length Bound}

We now exploit the contraction of the logarithmic residual to bound the expected transmission length. Recall from \eqref{eq:mean-residual-identity} that
\begin{equation}
    Cn(r) = r - \mathbb E[r'] + \eta_{n(r)} + e_{n(r)}(r).
\end{equation}
The reductions in the residual telescope over successive blocks, and their sum is at most the initial residual $a$. It therefore remains to bound the cumulative contribution of the type entropies and expected overshoots.

By \eqref{eq:selected-type-entropy} and the overshoot constraint in \eqref{eq:block_policy}, we have
\begin{equation}
    \eta_{n(r)} + e_{n(r)}(r) \leq \frac{1}{2}\mathcal V(r) + d_p + 1.
\end{equation}
On the other hand, by \eqref{eq:log-residual-contraction}, the expected reduction in the logarithmic residual satisfies
\begin{equation}
    \mathcal V(r) - \mathbb E[\mathcal V(r')] \geq \frac{1}{2}\mathcal V(r) - \frac{1}{2}\log\ln(1 + r) - g_p.
\end{equation}
Since both bounds have the same leading term and $\log\ln(1+r)=o(\mathcal V(r))$, for any fixed $\zeta>0$ and all sufficiently large $r$, we have
\begin{equation}
    \eta_{n(r)} + e_{n(r)}(r) \leq (1 + \zeta)\bigl(\mathcal V(r) - \mathbb E[\mathcal V(r')]\bigr).
\end{equation}
Thus, the overhead incurred by each block can be bounded in terms of the expected reduction in the logarithmic residual.

Combining this inequality with \eqref{eq:mean-residual-identity} and defining
\begin{equation}
    \mathcal W(r) = r + (1 + \zeta)\mathcal V(r),
\end{equation}
we obtain
\begin{equation}
    \label{eq:cost-potential-inequality-revised}
    Cn(r) \leq \mathcal W(r) - \mathbb E[\mathcal W(r')], \qquad r > r_{\mathrm c},
\end{equation}
for some finite threshold $r_{\mathrm c}>1$ depending only on $p$ and $\zeta$.

Let $S=\inf\{t\geq0:r_t\leq r_{\mathrm c}\}$ denote the first round at which the residual is at most $r_{\mathrm c}$. We first bound the expected number of channel uses up to round $S$.

For any integer $m\geq1$, define the bounded stopping time $S_m=\min\{S,m\}$. Since the event $\{t<S_m\}$ is determined by $H_t$, we can multiply \eqref{eq:cost-potential-inequality-revised} at $r=r_t$ by $\mathbf1\{t<S_m\}$, take expectations, and sum over $t=0,\ldots,m-1$. The potential terms telescope, giving
\begin{equation}
    C\mathbb E[N_{S_m}] \leq \mathcal W(a) - \mathbb E[\mathcal W(r_{S_m})] \leq \mathcal W(a),
\end{equation}
where the last inequality follows from the nonnegativity of $\mathcal W$. Since each block has length at least two, we have $2\mathbb E[S_m]\leq\mathbb E[N_{S_m}]$. Letting $m\to\infty$ and applying the monotone convergence theorem gives $\mathbb E[S]\leq\mathcal W(a)/(2C)<\infty$. Hence, $S$ is almost surely finite and, again by monotone convergence,
\begin{equation}
    \label{eq:large-regime-length-bound-revised}
    C\mathbb E[N_S] \leq \mathcal W(a) = a + (1 + \zeta)\log(1 + a).
\end{equation}

It remains to show that, once the residual is at most $r_{\mathrm c}$, the expected number of additional channel uses is bounded by a constant independent of $a$.

For any blocklength $n\geq2$, a positive log-dimension increment is at least one bit and occurs with probability
\begin{equation}
    \Pr[R_n > 0] = 1 - p^n - (1 - p)^n \geq q_p, \qquad q_p = 2p(1 - p) > 0.
\end{equation}
Hence, conditional on any measurement history before termination, the expected number of blocks until the next positive increment is at most $1/q_p$. Since at most $\lceil r_S\rceil$ positive increments are needed to reach the decoding threshold, we have
\begin{equation}
    \mathbb E[T - S \mid H_S] \leq \frac{\lceil r_S\rceil}{q_p} \leq \frac{\lceil r_{\mathrm c}\rceil}{q_p}.
\end{equation}
Furthermore, since the residual never increases and $n(r)$ is nondecreasing in $r$, each remaining block has length at most $n(r_{\mathrm c})$. Consequently,
\begin{equation}
    \label{eq:small-regime-length-bound-revised}
    \mathbb E[N - N_S \mid H_S] \leq \frac{n(r_{\mathrm c})\lceil r_{\mathrm c}\rceil}{q_p}.
\end{equation}

Taking expectations in \eqref{eq:small-regime-length-bound-revised} and combining the result with \eqref{eq:large-regime-length-bound-revised} yields
\begin{equation}
    \mathbb E[N] \leq \frac{a + (1 + \zeta)\log(1 + a) + B_{p,\zeta}}{C},
\end{equation}
where
\begin{equation}
    B_{p,\zeta} = \frac{C\,n(r_{\mathrm c})\lceil r_{\mathrm c}\rceil}{q_p}
\end{equation}
is finite and independent of $a$, completing the proof.
\hfill$\square$

\section{Proof of Proposition \ref{thm:achievability}}
\label{app:fixed-error-achievability}

For the initial-stop modification described in Section \ref{sec:fixed-error-achievability}, the error probability satisfies

\begin{equation}
    P_{\mathrm e} \leq q_0 + (1 - q_0)\delta = \varepsilon.
\end{equation}
Writing $N$ and $N'$ for the lengths of the block-based and modified schemes, respectively, gives
\begin{equation}
    \mathbb E[N'] = \frac{1 - \varepsilon}{1 - \delta}\mathbb E[N].
\end{equation}
Thus, it suffices to ensure $\mathbb E[N]\leq L$, where $L=\ell(1-\delta)/(1-\varepsilon)$.

Choosing $\delta=1/\ell$ adds only $\log\ell$ to the decoding threshold and reduces the available length budget from $\ell/(1-\varepsilon)$ by only a constant.
For sufficiently large $\ell$, this choice satisfies $\delta<\varepsilon$.
Set

\begin{equation}
    L = \frac{\ell - 1}{1 - \varepsilon},
    \qquad M = \left\lfloor2^{CL - (2 + \zeta)\log\ell}\right\rfloor.
\end{equation}
The exponent is eventually at least one, ensuring $M\geq2$. These choices give
\begin{align}
    a &= \log(M - 1) + \log\ell \leq CL - (1 + \zeta)\log\ell, \\
    \log(1 + a) &\leq \log(1 + CL) \leq \log\ell + c_{p,\varepsilon},
\end{align}
where $c_{p,\varepsilon}=\log(1+C/(1-\varepsilon))$.
Applying Lemma \ref{lem:expected-length} with $\zeta/2$ yields
\begin{equation}
    \mathbb E[N] \leq L - \frac{\zeta}{2C}\log\ell + \frac{(1 + \zeta/2)c_{p,\varepsilon} + B_{p,\zeta/2}}{C} \leq L
\end{equation}
for all sufficiently large $\ell$, since the negative logarithmic term eventually dominates the constant.
Hence the modified scheme satisfies both constraints.

Finally, rounding $M$ down costs at most one bit, so
\begin{equation}
    \log M \geq \frac{\ell C}{1 - \varepsilon} - (2 + \zeta)\log\ell - \frac{C}{1 - \varepsilon} - 1.
\end{equation}
Since $M^*(\ell,\varepsilon)\geq M$, this proves the claimed bound.

\section{Proof of the Converse}
\label{app:converse}

In the following, for a state $\rho_A$ on a system $A$, we denote its von Neumann entropy \cite{wilde2013quantum,watrous2018theory,simeone2026classical} by
\begin{align}
    \mathrm{S}(A) = \mathrm{S}(\rho_A) = -\operatorname{Tr}(\rho_A \log \rho_A).
\end{align}

The mutual information between two systems $A$ and $B$, and the conditional mutual information given a third system $Q$, are \cite{wilde2013quantum,watrous2018theory,simeone2026classical}
\begin{align}
    I(A;B) &= \mathrm{S}(A) + \mathrm{S}(B) - \mathrm{S}(AB), \\
    I(A;B \mid Q) &= \mathrm{S}(AQ) + \mathrm{S}(BQ) - \mathrm{S}(Q) - \mathrm{S}(ABQ).
\end{align}

Here $AB$ denotes the joint system.
For classical systems, these quantities reduce to their Shannon entropy and mutual information.
\subsection{Information Gained from One Output}

Fix a measurement history $h$ for which transmission has not stopped before channel use $n$. Let $Q$ denote the quantum memory retained by the receiver and $B$ the output of the $n$-th channel use. We show that
\begin{equation}
    \label{eq:converse-one-output}
    I(J;B \mid Q,h) \leq C.
\end{equation}

Since the channel is memoryless and the transmitted symbol $x_n(j)$ is determined by the message $j$, the channel output $B$ and the quantum memory $Q$ are independent conditioned on $J$ and $h$. Specifically, the joint state of $JQB$ conditioned on $h$ is
\begin{equation}
    \omega^h_{JQB} = \sum_{j=1}^M \pi_j(h)\ket j\bra j \otimes \sigma^h_{Q,j} \otimes \rho_{x_n(j)},
\end{equation}
where $\pi_j(h)=\Pr[J=j\mid h]$ and $\sigma^h_{Q,j}$ denotes the corresponding conditional state of the quantum memory. It follows that $I(Q;B\mid J,h)=0$.

Applying the chain rule for quantum mutual information, we obtain
\begin{align}
    I(J;B\mid Q,h) &= I(JQ;B\mid h)-I(Q;B\mid h) \nonumber\\
    &= I(J;B\mid h)+I(Q;B\mid J,h)-I(Q;B\mid h) \nonumber\\
    &\leq I(J;B\mid h),
\end{align}
where the inequality follows from the conditional independence established above and the nonnegativity of quantum mutual information.

Let $X_n=x_n(J)$ denote the transmitted symbol, whose conditional distribution is
\begin{equation}
    P_{X_n\mid h}(x) = \sum_{j:x_n(j)=x}\pi_j(h).
\end{equation}
Since the channel output depends on $J$ only through $X_n$, we have
\begin{align}
    I(J;B\mid h) &= I(X_n;B\mid h) \nonumber\\
    &= \chi(P_{X_n\mid h},W) \nonumber\\
    &\leq \max_{P_X}\chi(P_X,W) = C,
\end{align}
where $\chi(P_X,W)$ denotes the Holevo information of the channel $W$ under the input distribution $P_X$  \cite{wilde2013quantum,watrous2018theory,simeone2026classical}. This proves \eqref{eq:converse-one-output}.

\subsection{Information Budget at a Finite Horizon}

We now use \eqref{eq:converse-one-output} to bound the information available after $n$ possible channel uses.
Let $\mathsf R_n$ be the receiver's complete system, including its classical record and quantum memory.
The classical record includes its private random choices and, after stopping, its final estimate.
The initial system $\mathsf R_0$, including any time-zero stopping decision, is independent of $J$, so $I(J;\mathsf R_0)=0$.
After stopping, this system is frozen and no further channel output is received.

Before the $n$-th possible use, write $\mathsf R_{n-1}=\mathsf H Q$, where $\mathsf H$ contains the preceding measurement history and the classical information just described.
Immediately after receiving the channel output $B$, but before the receiver's next operation, write $\mathsf R_n^{+}=\mathsf H QB$.
On histories where transmission has already stopped, $B$ is a fixed dummy state independent of the joint system $JQ$.

The chain rule gives
\begin{align}
    I(J;\mathsf H Q) &= I(J;\mathsf H) + \sum_h\Pr[h]I(J;Q \mid h), \\
    I(J;\mathsf H QB) &= I(J;\mathsf H) + \sum_h\Pr[h]I(J;QB \mid h).
\end{align}

Receiving $B$ does not change the existing joint classical distribution of $J$ and $\mathsf H$, so the $I(J;\mathsf H)$ terms cancel.
On stopped histories the dummy output gives zero information gain.
Instead, for histories where $N\geq n$, the gain is $I(J;B\mid Q,h)\leq C$.
Therefore,

\begin{equation}
    \label{eq:converse-active-weight}
    \begin{aligned}
        I(J;\mathsf R_n^{+}) - I(J;\mathsf R_{n - 1}) &= \sum_h\Pr[h]\bigl(I(J;QB \mid h) - I(J;Q \mid h)\bigr) \\
        &\leq C\sum_{h:\,N \geq n}\Pr[h] = C\Pr[N \geq n].
    \end{aligned}
\end{equation}

These histories have total probability $\Pr[N\geq n]$, since the $n$-th use occurs exactly when $N\geq n$.
The receiver then applies a quantum operation to $\mathsf R_n^{+}$, retaining the measurement outcome and stopping decision as part of $\mathsf R_n$.
Averaging over all outcomes makes this a trace-preserving channel, so the data processing inequality gives

\begin{equation}
    I(J;\mathsf R_n) \leq I(J;\mathsf R_n^{+}).
\end{equation}
Combining this with \eqref{eq:converse-active-weight} gives
\begin{equation}
    \label{eq:converse-one-slot-budget}
    I(J;\mathsf R_n) - I(J;\mathsf R_{n - 1}) \leq C\Pr[N \geq n].
\end{equation}

Summing over $n=1,\ldots,m$ and using $I(J;\mathsf R_0)=0$, the information increments telescope as
\begin{equation}
    \label{eq:converse-finite-horizon}
    I(J;\mathsf R_m) \leq C\sum_{n = 1}^m\Pr[N \geq n] = C\mathbb E[\min\{N,m\}].
\end{equation}
The last equality follows from $\min\{N,m\}=\sum_{n=1}^m\mathbf1\{N\geq n\}$.
\subsection{From Information to Decoding Error}

To apply Fano's inequality at a finite horizon $m$, define $\widehat J^{[m]}$ to be the receiver's final estimate if $N\leq m$ and an arbitrary fixed message otherwise. Let $e_m=\Pr[\widehat J^{[m]}\neq J]$. Since $\widehat J^{[m]}$ and $\widehat J$ can differ only if $N>m$, we have
\begin{equation}
    |e_m-P_{\mathrm e}|\leq\Pr[N>m]\longrightarrow0,
\end{equation}
where convergence follows from $\mathbb E[N]<\infty$.

Since $\widehat J^{[m]}$ is obtained from $\mathsf R_m$, the data processing inequality, Fano's inequality, and \eqref{eq:converse-finite-horizon} yield
\begin{align}
    \log M &= I(J;\widehat J^{[m]})+H(J\mid\widehat J^{[m]}) \nonumber\\
    &\leq I(J;\mathsf R_m)+h_2(e_m)+e_m\log(M-1) \nonumber\\
    &\leq C\mathbb E[\min\{N,m\}]+h_2(e_m)+e_m\log(M-1).
\end{align}
Letting $m\to\infty$ and using the monotone convergence theorem and the continuity of the binary entropy function gives
\begin{equation}
    \log M\leq C\mathbb E[N]+h_2(P_{\mathrm e})+P_{\mathrm e}\log(M-1),
\end{equation}
which proves \eqref{eq:converse-fano}.

Finally, under the constraints $\mathbb E[N]\leq\ell$ and $P_{\mathrm e}\leq\varepsilon$, using $h_2(P_{\mathrm e})\leq1$ and $\log(M-1)\leq\log M$, we obtain
\begin{equation}
    (1-\varepsilon)\log M\leq(1-P_{\mathrm e})\log M\leq C\ell+1.
\end{equation}
This proves \eqref{eq:finite-length-converse}.
\hfill$\square$
\end{document}